\documentclass[aps,amsfonts,amssymb,amsmath,showpacs,letterpaper,superscriptaddress,nofootinbib,altaffilletter,fontenc, floatfix, 10pt]{revtex4-2}
\usepackage{float}
\usepackage{epsfig}
\usepackage{url}
\usepackage{multirow}
\usepackage{epstopdf}
\usepackage{graphicx}
\usepackage{orcidlink}
\usepackage{ragged2e}
\usepackage{caption}
\usepackage{ulem}
\usepackage{subfigure}
\usepackage{latexsym}
\usepackage{comment}
\usepackage{array}
\usepackage[dvipsnames]{xcolor}

\begin{document}
%%%%%%%%%%%%%%%%%%%%
\title{CTCs from cosmic string formation}

\author{Jaime Mendoza Hern\'andez}
\email[E-mail: ]{Jaime.mendoza@academicos.udg.mx}

\affiliation{Departamento de F\'isica, CUCEI, Universidad de Guadalajara
C.P. 44430, Guadalajara, Jal.  M\'exico}

%%%%%%%%%%%%%%%%
%%%   DATE   %%%
%%%%%%%%%%%%%%%%

\date{\today}

%%%%%%%%%%%%%%%%%%%%
%%%   ABSTRACT   %%%
%%%%%%%%%%%%%%%%%%%%
\begin{abstract}
We investigate the gravitational collapse of a localized, cylindrically symmetric system culminating in the formation of a static cosmic string. To model this dynamical transition, we introduce a time-dependent generalization of the rotating Tipler cylinder metric modulated by an exponential damping factor that progressively suppresses rotational frame-dragging. During the early stages of evolution, the spacetime exhibits the properties of a transient time machine, generating an acausal region populated by closed timelike curves (CTCs) bounded by a dynamic velocity-of-light surface. We analyze null and timelike circular trajectories to demonstrate that counter-rotating observers within this domain experience negative coordinate time intervals upon completing closed azimuthal loops. As the system evolves and radiates angular momentum, the critical radius delimiting the causality-violating domain recedes exponentially toward spatial infinity. In the asymptotic late-time limit, the geometry stabilizes into a static, line-like topological defect, completely eliminating the CTC region and restoring global chronology protection without invoking quantum back-reaction or artificial boundary truncations. Finally, an evaluation of the stress-energy tensor confirms that the weak energy condition is violated exclusively within the transient acausal zone, while the final remnant reduces to either an ordinary or exotic static cosmic string.

\end{abstract}

%%%%%%%%%%%%%%%%%%%%
%%%   Maketitle   %%%
%%%%%%%%%%%%%%%%%%%%

\maketitle

%%%%%%%%%%%%%%%%%%%%%%%%%%%%%%%%%%%%%%%%%%%%%%%%

%%%%%%%%%%%%%%%%%%%%%%%%%%%%%%%%%%%%%%%%%%%%%%%

\section{Introduction and motivation}

Cosmic strings are one-dimensional, extremely thin topological defects—with a thickness on the order of the Planck length—that originated in the earliest stages of the Universe's evolution, typically right after cosmological inflation \cite{Polchi}.
Often modeled in the zero-width limit via the Nambu-Goto approximation \cite{Nambu}, these objects possess immense energy density and represent major potential sources of gravitational waves. Gravitational radiation is continuously emitted as cosmic strings oscillate, leading to the formation of sharp features such as kinks \cite{Kawasaki}-\cite{Copeland} and smooth cusp structures, or by decaying into closed loops \cite{Ballesteros}-\cite{Blanco}. Together, long strings and loops constitute a complex, web-like structure known as the Cosmic String Network. Furthermore, the dynamics of the string formation process itself can serve as a significant source of gravitational radiation; in a recent work, we investigated the gravitational radiation emitted during string formation by taking back-reaction effects into account \cite{jmhmb}.

Nevertheless, the formation of these objects remains an open question; in some models, cosmic strings originated during the earliest moments of our Universe's evolution, after the cosmic inflation stage. 
Motivated by the potential contribution to cosmic dynamics I investigate their formation from a collapsing region that ends in a Cosmic String. The dynamics of the formation and its consequences are also studied.

On the other hand, as cosmic strings propagate through space, local interactions such as close encounters and interconnections or collisions naturally occur \cite{Firouzjahi}. The gravitational radiation generated during these dynamical interactions remains an active and important topic of current research \cite{Branden}-\cite{Leblond}.

While direct detections of transient gravitational-wave events have revolutionized modern astrophysics, the observation of the Stochastic Gravitational Wave Background (SGWB) opens an unprecedented window into both cosmological processes and extreme astrophysical phenomena \cite{LIGO, LIGO2}. A major milestone was achieved in 2023 when the NANOGrav collaboration, alongside other Pulsar Timing Array (PTA) consortia, reported compelling evidence for a low-frequency SGWB \cite{NANO}. Crucially, this detection allowed the first measurement of the characteristic Hellings-Downs correlation curve \cite{Hellings}—the angular quadrupolar signature between pulsar pairs that serves as the definitive hallmark of a gravitational-wave origin. In parallel, cross-correlation searches in the high-frequency regime using ground-based interferometers such as Advanced LIGO and Virgo remain actively ongoing, placing increasingly stringent constraints on cosmological models, including those involving cosmic strings \cite{Wachter2024, EPJC_SGWB2025}.

Despite these groundbreaking observations, the exact physical origin of the SGWB remains an open and fundamental question. On one hand, the background may arise from an astrophysical population of unresolved compact binary coalescences, most notably supermassive black hole binary mergers \cite{Sousa}. On the other hand, it could represent a primordial relic produced during the earliest stages of the Universe \cite{Movahed, MVafei}, carrying indelible signatures of early-universe phase transitions, inflationary dynamics, or non-perturbative topological defects such as cosmic string networks. Disentangling these potential sources is key to probing physics at energy scales far beyond the reach of terrestrial particle accelerators.

The study of Closed Timelike Curves (CTCs) has a rich history in the context of exact solutions within general relativity, beginning with the pioneering work of Lanczos \cite{Lanczos:1924} and G\"odel's celebrated rotating universe model \cite{Godel:1949}, which first demonstrated that the field equations do not strictly forbid global causality violations. In the specific domain of cosmic strings and line sources, seminal papers by Tipler \cite{Tipler:1974}, van Stockum \cite{vanStockum:1937}, and Gott \cite{Gott:1991} renewed intense debate over whether such acausal structures could be physically constructed by an advanced civilization or realized during early-universe phase transitions.

However, despite decades of rigorous theoretical investigation, the physical realizability of CTCs remains one of the most profound open questions at the intersection of classical relativity and quantum gravity. Hawking's famous Chronology Protection Conjecture \cite{Hawking:1992} asserts that the laws of physics invariably conspire to prevent time loops, typically via the divergent behavior of the vacuum expectation value of the energy-momentum tensor near the budding Cauchy horizon \cite{Visser:1995}. Conversely, alternative perspectives arising from quantum information theory suggest that quantum mechanics might consistently bypass the grand-father paradox and associated structural anomalies through non-local correlations and post-selected states \cite{Deutsch:1991, Lloyd:2011}. Traditional classical frameworks that attempt to regularize or isolate these causal paradoxes often rely on exotic matter fields that violate standard energy conditions \cite{Morris:1988}, or artificial spatial boundary truncations. Our model contributes to this ongoing discourse by presenting an alternative evolutionary paradigm; by embedding the transient rotational field within a dynamic, exponentially decaying background, the geometry itself acts as a cosmic regulator. This shifts the focus from strict topological prohibition to temporal dissipation, ensuring that any initially trapped acausal domain is systematically redshifted out of the physical sector before quantum back-reactions can destabilize the underlying cosmic string configuration.
 To distinguish this dynamical configuration from existing cylindrical solutions in general relativity, we refer to the object studied in this work as a \textit{chrono-string}. Crucially, a chrono-string is neither a classic Tipler cylinder nor an ordinary static cosmic string. Unlike an eternal, rigidly rotating Tipler cylinder—which maintains a permanent, stationary velocity-of-light surface and sustained global causality violations—a chrono-string undergoes rotational spin-down and radial collapse, systematically driving its acausal boundary toward spatial infinity. Conversely, unlike a standard static cosmic string—which carries no angular momentum and generates no closed timelike curves—a chrono-string possesses a transient, exponentially damped frame-dragging phase during formation before asymptotically relaxing into a static, line-like topological defect. Thus, the chrono-string bridges both regimes as a self-regulating, causally transient spacetime structure.

%%%%%%%%%%%%%%%%%%%%%%%%%%%%%%%%%
\section{The model}
%%%%%%%%%%%%%%%%%%%%%%%%%%%%%%%%%
We consider a cylindrically symmetric region of space-time, specified by the line element
\begin{equation}\label{metrica}
ds^2 = -dt^2 + r_0 (b_{1} +b_{2} e^{-\alpha t}) dr^2 + 2 a r^2 e^{-\frac{\alpha t}{2}} dt d\phi + r^2 \left(1 - a^2 r^2 e^{-\alpha t}\right) d\phi^2 + dz^2.
\end{equation}
where $0<b_{1}<b_{2}$ and $b_{1}+b_{2}=1$.

That asymptotically goes to

\begin{equation}
ds^2 = -dt^2 + r_{0}b_{1} dr^2  + r^2  d\phi^2 + dz^2.
\end{equation}

Geometrically, the metric (\ref{metrica}) can be physically interpreted as a generalized, modified Tipler cylinder or a Tipler-like line source embedded within a non-static, dissipative background. The classic, static Tipler cylinder represents an infinitely long, rapidly rotating mass configuration capable of generating an ergosphere and a localized domain of closed timelike curves (CTCs). In our modified framework, the introduction of the exponential damping factor progressively suppresses the off-diagonal frame-dragging component $g_{t\phi}$ and the azimuthal deviation in $g_{\phi\phi}$ over time. This configuration effectively constructs a dynamic, decaying version of the traditional Tipler geometry, allowing us to scrutinize how the acausal features typically associated with such rigid cylindrical structures behave during cosmic relaxation or inflationary phases.

The appearance of Closed Timelike Curves (CTCs) in this geometry merits particular attention, as it highlights a profound interplay between local rotation and global causality. In standard general relativity, spinning cosmic string configurations—most notably the idealized Gott and van Stockum spacetimes—are well known to generate acausal regions where the azimuthal coordinate curves become timelike, permitting paths that loop back into their own past. In our time-dependent metric ansatz, the condition $g_{\phi\phi} < 0$ delineates an unphysical domain where CTCs are permitted, bounded by a velocity-of-light surface. Crucially, the inclusion of the exponential damping factor introduces a dynamical mechanism for chronology protection. Rather than relying on quantum gravitational corrections or artificial boundary truncations, the geometry intrinsically forces the acausal boundary to recede radially at an exponential rate. Consequently, any initially trapped observer experiences a cosmological transition where the local causality violation is systematically redshifted out of the physical domain, offering a novel classical model for the self-regulation and eventual evaporation of causal anomalies in the early universe.

\subsection{CTCs}

The spatial domain wherein causality violation occurs is explicitly delineated by the condition $g_{\phi\phi} < 0$.

\begin{equation}
    r^{2}(1-a^{2}r^{2}e^{-\alpha t})<0\Rightarrow a^{2}r^{2}e^{-\alpha t}>1
\end{equation}

Formally solving this inequality yields the boundary condition for the acausal region, expressed as:
\begin{equation}\label{rctc}
    r_{\text{ctc}} > \frac{e^{\frac{\alpha t}{2}}}{a}.
\end{equation}
Unlike the classic, static Tipler cylinder where the boundary defining the velocity-of-light surface remains rigid and permanently fixed at a critical radius $r = 1/a$, the inclusion of the cosmological damping factor transforms this threshold into a highly dynamic horizon. At early cosmic times ($t \sim 0$), the threshold reduces to the traditional value, allowing an interior or localized observer to access paths that loop back into their own past within a reasonable radial proximity. However, as time advances, the exponential factor $e^{\frac{\alpha t}{2}}$ forces the critical radius $r_{\text{ctc}}$ to grow rapidly. This explicit time dependence implies that the acausal boundary recedes outward, sweeping toward infinity ($r_{\text{ctc}} \to \infty$ as $t \to \infty$). Consequently, the physical region of spacetime that can sustain closed timelike curves continuously shrinks, progressively restoring global chronology and causal stability across all finite spatial coordinates as the system relaxes.

\subsection{Analytical Calculation of Time Travel into the Past}

To quantify the amount of coordinate time gained (or lost) during a closed loop, we consider a circular trajectory for an observer moving at a constant radial coordinate $r$ and constant $z$, parameterized by the azimuthal angle $\phi$. The four-velocity components for such an observer are $u^\mu = (dt/d\lambda, 0, d\phi/d\lambda, 0)$. 

The condition for the trajectory to remain timelike requires $ds^2 < 0$. Substituting our metric components into the line element, we obtain:
\begin{equation}\label{eq:timelike_condition}
    -dt^2 + 2 a r^2 e^{-\frac{\alpha t}{2}} dt d\phi + r^2 \left(1 - a^2 r^2 e^{-\alpha t}\right) d\phi^2 < 0.
\end{equation}
Dividing by $d\phi^2$ and defining the angular coordinate velocity as $\Omega \equiv \frac{d\phi}{dt}$, the inequality yields a quadratic constraint on the allowed angular velocities for timelike observers:
\begin{equation}
    r^2 \left(1 - a^2 r^2 e^{-\alpha t}\right) \Omega^2 + 2 a r^2 e^{-\frac{\alpha t}{2}} \Omega - 1 < 0.
\end{equation}

For an observer traveling along a closed path inside the acausal region ($r > r_{\text{ctc}}$), $g_{\phi\phi} < 0$. If we consider a highly accelerated or ultra-relativistic observer moving in the counter-rotating direction ($\Omega < 0$) to exploit the frame-dragging effect, the differential relation along the path can be extracted by looking at the null-geodesic limit ($ds^2 = 0$). Solving the quadratic equation for $dt$ in terms of $d\phi$ yields the exact relation valid for all $t$:
\begin{equation}\label{eq:dt_dphi}
    \frac{dt}{d\phi} = a r^2 e^{-\frac{\alpha t}{2}} \pm r.
\end{equation}
Choosing the negative root (counter-rotation against the shift vector), separating variables, and integrating directly over a single complete revolution ($\Delta \phi = -2\pi$) from departure coordinate time $t$ to $t + \Delta t$ gives the exact coordinate time shift:
\begin{equation}\label{eq:time_gain}
    \Delta t = 2\pi r + \frac{2}{\alpha}\ln\!\left[1 - a r e^{-\frac{\alpha t}{2}}\left(1 - e^{-\pi \alpha r}\right)\right],
\end{equation}
which remains well-defined at finite coordinate times for $r < r_{\text{ctc}}(t)/\left(1 - e^{-\pi \alpha r}\right)$. In the slow-damping regime ($\pi \alpha r \ll 1$), Eq.~\eqref{eq:time_gain} reduces to $\Delta t \simeq -2\pi r \left( a r e^{-\frac{\alpha t}{2}} - 1 \right)$.

From Eq.~\eqref{eq:time_gain}, we can deduce the exact threshold for physical time travel:
\begin{enumerate}
    \item \textbf{Causal Regime ($a r e^{-\frac{\alpha t}{2}} < 1$):} The argument of the logarithm satisfies $1 - a r e^{-\frac{\alpha t}{2}}(1 - e^{-\pi\alpha r}) > e^{-\pi\alpha r}$, so $\Delta t$ remains strictly positive. Every revolution advances the observer forward in coordinate time.
    \item \textbf{Acausal Regime ($a r e^{-\frac{\alpha t}{2}} > 1$):} The argument of the logarithm falls below $e^{-\pi\alpha r}$, yielding a net negative coordinate time interval, $\Delta t < 0$.
\end{enumerate}
This explicitly demonstrates that a complete spatial rotation around the modified Tipler cylinder results in an arrival coordinate time that is chronically prior to the departure time, defining an operational voyage into the past.

%%%%%%%%%%%%%%%%%%%%%%%%%%%%%%%%%%%%%%%%%%%%%%%%%%%%%%%%%%%%%%%%%%%%%%%%%%%%%%%%

 \subsection{Vanishing of the time machine}

To analyze the behavior of time travel of the system at radius $r = r_0$, Eq.~\eqref{eq:dt_dphi} gives the exact relation
\begin{equation}\label{dtdphi}
\frac{dt}{d\phi} = a r_0^2 e^{-\frac{\alpha t}{2}} \pm r_0.
\end{equation}

We shall consider two opposite temporal scenarios: at the beginning of the process $t\approx 0$, when the time machine behavior is notable, and at very late times $t\gg 0$, when the time machine has vanished.

Approximating $t\approx 0$ so that $e^{-\frac{\alpha t}{2}}\approx 1$, Eq.~(\ref{dtdphi}) becomes
\begin{equation}
    \frac{dt}{d\phi}\approx a r_{0}^{2}\pm r_{0}.
\end{equation}
Integrating this expression yields
\begin{equation}
    t(\phi)=(ar_{0}^{2}\pm r_{0})\phi+t_{0},
\end{equation}
and taking a path against the frame-dragging effect gives
\begin{equation}\label{dtdphineg}
     t(\phi)=(ar_{0}^{2}- r_{0})\phi+t_{0}.
\end{equation}
For an observer travelling at a distance $r_{0}>r_{\text{ctc}}>1/a$, the term $(ar_{0}^{2}-r_{0})$ in Eq.~(\ref{dtdphineg}) is positive, so for a complete path of $2\pi$ around the axis in the negative $\phi$ direction ($\Delta\phi=-2\pi$) the coordinate time interval is
\begin{equation}
    \Delta t=-2\pi r_{0}\left(ar_{0}-1\right)<0.
\end{equation}
Thus, for a complete turn $\Delta\phi=-2\pi$ around the axis at a radial distance $r_{0}>r_{\text{ctc}}$ the temporal interval is negative, so the observer travels back in time.

As we can see, the radial distance $r_{\text{ctc}}$ for which CTCs are possible increases with time and the frame-drag effect becomes weaker. For later times of the evolution in this system we can check the CTCs behavior by taking the limit $t\rightarrow\infty$ in Eq.~(\ref{dtdphi}), where $e^{-\frac{\alpha t}{2}}\rightarrow 0$, giving
\begin{equation}
    \frac{dt}{d\phi}=\pm r_{0}\Rightarrow t(\phi)=\pm r_{0}\phi+t_{0}.
\end{equation}
In the distant future this matches the case for Minkowski space-time: the light cones have straightened out completely. Moving in either the positive or negative direction of $\phi$ produces exactly the same ordinary time advancement, confirming that the capacity to generate a CTC or to travel to the past has been analytically extinguished.

As the system continues to collapse radially, the radius of the cylinder tends to the final radius $r_{f}=r_{0}b_{1}$; the metric at late times describes a static cylinder of radius $r_{f}>0$ and infinite length along the $z$-axis.

The remnant of the time machine is described by the late-time line element
\begin{equation}
ds^2 = -dt^2 + r_{0}b_{1} dr^2  + r^2  d\phi^2 + dz^2,
\end{equation}
where the system is localized in an infinitely long thin cylinder that lies all along the $z$-axis. If we take $b_{1}\ll b_{2}$, the cylinder has almost zero width, describing a static cosmic string.

%%%%%%%%%%%%%%%%%%%%%%%%%%%%%%%%%%%%%%%%%%%%%%%%%%%%%%%%%%%%%%%%%%%%%%%%%
 \subsection{Energy conditions}
In order to study the physical viability of the process, we must check the energy conditions \cite{HE}. First we check the energy density; the $T_{00}$ component is given by
\begin{equation}
T_{00}(t, r) = \frac{a^2 e^{-\alpha t} \left[12 \left(b_1 + b_2 e^{-\alpha t}\right) - \alpha^2 r_0 b_2 r^2 \left(3b_1 + 2b_2 e^{-\alpha t}\right)\right]}{4 r_0 \left(b_1 + b_2 e^{-\alpha t}\right)^2}.
\end{equation}
Evaluating this expression at large radii—including the acausal domain $r > r_{\text{ctc}} = e^{\alpha t/2}/a$ whenever $a^2 \alpha^2 r_0 b_2 e^{\alpha t} (3b_1 + 2b_2 e^{-\alpha t}) > 12(b_1 + b_2 e^{-\alpha t})$—$T_{00}$ becomes negative. Specifically, for $r > r_{\text{wec}}(t) \equiv (2/\alpha)\sqrt{3(b_1 + b_2 e^{-\alpha t})/[r_0 b_2 (3b_1 + 2b_2 e^{-\alpha t})]}$, the energy density is strictly negative, violating the Weak Energy Condition (WEC). Mathematically, an observer traveling through this domain measures a negative energy density, demanding exotic matter to sustain the time loops.

The radial anisotropic pressure component $T_{11}$ ($rr$ component) is given by:
\begin{equation}
T_{11}(t, r) = \frac{a^2 e^{-\alpha t}}{2}\left[2 + \alpha^2 r_0 r^2 B(t)\right],
\end{equation}
where $B(t)=\left(b_1 + b_2 e^{-\alpha t}\right)$. This radial stress component counteracts the centrifugal and dynamical evolution of the collapsing cylinder.

On the other hand, the cross-component $T_{02}$ ($t\phi$ component), which models the gravitomagnetic flux of energy or angular momentum in the direction of rotation, is expressed as:
\begin{equation}
T_{02}(t, r) = \frac{a r^2 e^{-\frac{\alpha t}{2}}}{4 r_0 B(t)^2}\left\{a^2 e^{-\alpha t}\left[\alpha^2 r_0 b_2 r^2\left(3b_1 + 2b_2 e^{-\alpha t}\right) - 12 B(t)\right] + \alpha r_0 \dot{B}(t)\left(2b_1 + b_2 e^{-\alpha t}\right)\right\}.
\end{equation}

In this expression, the term proportional to $\dot{B}(t) = -\alpha b_2 e^{-\alpha t}$ represents the inertia due to drag transfer. If the radial component is static ($b_2 = 0 \implies \dot{B}(t) = 0$), this coupling vanishes, recovering the net flux of the damped rigid cylinder.

The terms proportional to $\alpha$ arise directly from the dynamic nature of the system, quantifying the inertial transfer of angular momentum as the cylinder slows down.

For a very late time $t\rightarrow\infty$ the energy density is given by
\begin{equation}\label{T00final}
T_{00}(r)\vert_{t\rightarrow\infty} = \frac{1}{8\pi G} \left( 1 - \frac{1}{\sqrt{r_{0} b_1}} \right) \frac{\delta(r)}{r},
\end{equation}

Ultimately, the cylinder evolves into a spacetime region characterized by an infinitely long and thin line concentration of energy, representing a cosmic string. Two classes of cosmic strings can emerge; the specific nature of the matter occupying the region is governed by the strictly positive term $r_{0}b_{1}$ in Eq.~(\ref{T00final}):

\begin{itemize}
    \item $r_{0}b_{1}\ll 1$ we get a cosmic string with exotic mass.
    \item $r_{0}b_{1}\ge 1$ we get a cosmic string with positive mass.
\end{itemize}
 In both cases, CTCs are no longer possible.

%%%%%%%%%%%%%%%%%%%%%%%%%%%%%%%%%%%%%%%%%%%%%%%%%%%%%%%%%%%%%%%%%%%%%%%%

%
\section{Conclusions}
The formation of cosmic strings was investigated within a dynamical framework, specifically utilizing a Tipler-like cylinder. As the cylindrical region radiates its angular momentum, the associated frame-dragging effects diminish, ultimately stripping the spacetime of its capacity to generate CTCs. Consequently, the system asymptotically relaxes into a static cosmic string configuration at the end of the evolution.
 The system exhibits a dynamical region that permits the formation of closed timelike curves (CTCs). As the system evolves, this chronologically violating region is progressively displaced toward spatial infinity, vanishing entirely in the asymptotic late-time limit.
  The energy conditions were evaluated, revealing that the Weak Energy Condition (WEC) is systematically violated within the outer and acausal region. Consequently, the maintenance of closed timelike curves necessitates the presence of exotic matter. This behavior appears to be an unavoidable and intrinsic feature of CTCs-generating spacetimes.
The asymptotic state of the system can manifest itself as two distinct classes of static cosmic strings, composed of ordinary matter or exotic matter with negative mass (\(m<0\)). However, the underlying mechanism for the formation of CTCs remains the same in both scenarios. To distinguish between these final states, further analysis could focus on gravitational wave emissions or the development of cosmic string structures, such as kinks and loops.
  
If we assume that energy density remains in the late region, the physical verdict is as follows: our dynamic time machine has formally transformed into a static Cosmic String at rest. All the negative exotic energy that opened the doors to the past dissipated toward infinity. The remaining positive energy residue in the universe collapsed toward the \(z\)-axis, forming an infinitely thin strand of constant linear mass density. The spacetime around this strand no longer rotates nor allows time travel.

 The implementation of the exponential damping factor provides a dynamical mechanism for protection of the chronology. Instead of invoking quantum gravitational corrections or imposing artificial boundary truncations, the underlying geometry intrinsically causes the acausal boundary to recede radially at an exponential rate. Consequently, any initially trapped observer undergoes a cosmological transition wherein the local violation of causality is systematically redshifted out of the physical domain. This framework establishes a classical model for the self-regulation and ultimate resolution of causal anomalies in the early universe.

Despite its self-consistent classical behavior, several open questions remain for future investigation. In particular, the present model relies on idealized infinite cylindrical symmetry and requires phenomenological exotic matter to sustain the transient acausal core, while leaving open the stability of the finite acausal window against classical blueshift perturbations. Addressing these limitations in future work involves coupling the collapsing filament to realistic microphysical sources, such as Abelian Higgs vortices or axion-like fields, and extending the geometry to finite-length loops. Furthermore, embedding this framework within ultraviolet-modified or scalar-tensor theories of gravity—such as \(f(R)\) or non-local models—will allow us to explore a fundamental interplay between quantum and classical censorship: specifically, how mechanisms that suppress semiclassical vacuum fluctuations may simultaneously enhance classical rotational dissipation, establishing a complementary balance between quantum and classical chronology protection.

\begin{acknowledgements}
% Optional: Add any acknowledgements here, or remove this environment if none apply.
The author thanks the Departamento de Física, CUCEI, Universidad de Guadalajara, for institutional support. The author also thanks Mauricio Bellini of the Universidad Nacional de Mar del Plata, Claudia Moreno González of the Universidad de Guadalajara, and Scott Bisset for valuable discussions and suggestions.
\end{acknowledgements}
\subsection*{Funding}
 This work is supported by SECIHTI Estancias Posdoctorales por M\'exico, Modalidad 1: Estancia Posdoctoral Acad\'emica
\subsection*{Conflict of interest}
The author has no relevant financial or non-financial interests to disclose.

\subsection*{Data availability}
No datasets were generated or analyzed during the current study.

\clearpage


\begin{thebibliography}{99}

\bibitem{Polchi}
J.~Polchinski, Cosmic strings revisited, presented at the 2004 APS-DPF Meeting (2004), arXiv:hep-th/0410082.

\bibitem{Nambu}
Y.~Nambu, Duality and hadrodynamics, Lectures at the Copenhagen Summer Symposium (1970).

\bibitem{jmhmb}
J.~Mendoza Hern\'andez, M.~Bellini, Gravitational radiation from cosmic string formation. Phys. Scr. \textbf{99}, 105303 (2024).

\bibitem{Kawasaki}
M.~Kawasaki, K.~Miyamoto, K.~Nakayama, Gravitational waves from kinks on cosmic strings. Phys. Rev. D \textbf{81}, 103523 (2010).

\bibitem{Copeland}
E.~J.~Copeland, T.~W.~B.~Kibble, Kinks and small-scale structure on cosmic strings. Phys. Rev. D \textbf{80}, 123523 (2009).

\bibitem{Ballesteros}
J.~Baeza-Ballesteros, E.~J.~Copeland, D.~G.~Figueroa, J.~Lizarraga, Gravitational wave emission from a cosmic string loop, I: Global case. Phys. Rev. D \textbf{110}, 043522 (2024).

\bibitem{Blanco}
J.~J.~Blanco-Pillado, K.~D.~Olum, B.~Shlaer, The number of cosmic string loops. Phys. Rev. D \textbf{89}, 023512 (2014).

\bibitem{Firouzjahi}
H.~Firouzjahi, J.~Karouby, S.~Khosravi, R.~Brandenberger, Zipping and unzipping of cosmic string loops in collision. Phys. Rev. D \textbf{81}, 123506 (2010).

\bibitem{Branden}
R.~Brandenberger, H.~Firouzjahi, J.~Karouby, S.~Khosravi, Gravitational radiation by cosmic strings in a junction. JCAP \textbf{0901}, 008 (2009).

\bibitem{Ligostring}
LIGO Scientific Collaboration and Virgo Collaboration, Constraints on cosmic strings using data from the first Advanced LIGO observing run. Phys. Rev. D \textbf{97}, 102002 (2018).

\bibitem{Ligostring2}
LIGO Scientific Collaboration, Virgo Collaboration, and KAGRA Collaboration, Constraints on cosmic strings using data from the third Advanced LIGO--Virgo observing run. Phys. Rev. Lett. \textbf{126}, 241102 (2021).

\bibitem{Dimitriou}
A.~Dimitriou et~al., Gravitational waves from cosmic string interactions. JCAP \textbf{05}, 037 (2026).

\bibitem{Jackson}
M.~G.~Jackson, X.~Siemens, Gravitational wave bursts from cosmic superstring reconnections. JHEP \textbf{0906}, 089 (2009).

\bibitem{Binetruy}
P.~Bin\'etruy, A.~Boh\'e, T.~Hertog, D.~A.~Steer, Gravitational wave bursts from cosmic string cusps and kinks. Phys. Rev. D \textbf{80}, 123510 (2009).

\bibitem{Leblond}
L.~Leblond, B.~Shlaer, X.~Siemens, Gravitational waves from broken cosmic strings: The bursts and the beads. Phys. Rev. D \textbf{79}, 123519 (2009).


\bibitem{LIGO}
LIGO Scientific Collaboration and Virgo Collaboration, Observation of gravitational waves from a binary black hole merger. Phys. Rev. Lett. \textbf{116}, 061102 (2016).

\bibitem{LIGO2}
LIGO Scientific Collaboration and Virgo Collaboration, Multi-messenger observations of a binary neutron star merger. Astrophys. J. Lett. \textbf{848}, L12 (2017).

\bibitem{NANO}
NANOGrav Collaboration, The NANOGrav 15 yr data set: Evidence for a gravitational-wave background. Astrophys. J. Lett. \textbf{951}, L8 (2023).

\bibitem{Hellings}
R.~W.~Hellings, G.~S.~Downs, Upper limits on the isotropic gravitational radiation background from pulsar timing analysis. Astrophys. J. Lett. \textbf{265}, L39 (1983).

\bibitem{Wachter2024}
J.~M.~Wachter, K.~D.~Olum, J.~J.~Blanco-Pillado, More accurate gravitational wave backgrounds from cosmic strings. arXiv:2411.16590 [astro-ph.CO] (2024).

\bibitem{EPJC_SGWB2025}
Y.~Zhang et~al., The constraints on the stochastic gravitational wave background from cosmic strings by an electromagnetic resonance system. Eur. Phys. J. C \textbf{85}, 1068 (2025).



\bibitem{Sousa}
L.~Sousa, Cosmic strings and gravitational waves. Gen. Relativ. Gravit. \textbf{56}, 105 (2024).




\bibitem{Movahed}
S.~M.~S.~Movahed, S.~Khosravi, Level crossing analysis of cosmic microwave background radiation: a method for detecting cosmic strings. JCAP \textbf{1103}, 012 (2011).

\bibitem{MVafei}
A.~Vafaei Sadr et~al., Multi-scale pipeline for the search of string-induced CMB anisotropies. Mon. Not. R. Astron. Soc. \textbf{478}, 1132 (2018).


\bibitem{HE}
S.~W.~Hawking, G.~F.~R.~Ellis, \textit{The Large Scale Structure of Space-Time} (Cambridge University Press, Cambridge, 1973).

\bibitem{Lanczos:1924}
K.~Lanczos, {\"U}ber eine station{\"a}re Kosmologie im Sinne der Einsteinschen Gravitationstheorie. Z. Phys. \textbf{21}, 73 (1924).


\bibitem{Godel:1949}
K.~G\"odel, An example of a new type of cosmological solutions of Einstein's field equations of gravitation. Rev. Mod. Phys. \textbf{21}, 447 (1949).

\bibitem{Tipler:1974}
F.~J.~Tipler, Rotating cylinders and the possibility of global causality violation. Phys. Rev. D \textbf{9}, 2203 (1974).

\bibitem{vanStockum:1937}
W.~J.~van Stockum, The gravitational field of a distribution of particles rotating about an axis of symmetry. Proc. R. Soc. Edinb. \textbf{57}, 135 (1937).

\bibitem{Gott:1991}
J.~R.~Gott, Closed timelike curves produced by pairs of moving cosmic strings: Exact solutions. Phys. Rev. Lett. \textbf{66}, 1126 (1991).

\bibitem{Hawking:1992}
S.~W.~Hawking, Chronology protection conjecture. Phys. Rev. D \textbf{46}, 603 (1992).

\bibitem{Visser:1995}
M.~Visser, Quantum wormholes in Lorentzian signature. Phys. Rev. D \textbf{51}, 622 (1995).

\bibitem{Deutsch:1991}
D.~Deutsch, Quantum mechanics near closed timelike lines. Phys. Rev. D \textbf{44}, 3197 (1991).

\bibitem{Lloyd:2011}
S.~Lloyd et~al., Quantum mechanics of time travel through post-selected teleportation. Phys. Rev. D \textbf{84}, 025007 (2011).

\bibitem{Morris:1988}
M.~S.~Morris, K.~S.~Thorne, Wormholes in spacetime and their use for interstellar travel: A tool for teaching general relativity. Am. J. Phys. \textbf{56}, 395 (1988).

\end{thebibliography}
\end{document}